\documentclass[11pt]{article}
\usepackage[margin=1in]{geometry}
\usepackage[T1]{fontenc}
\usepackage{lmodern}
\usepackage{amsmath,amssymb,mathtools,array}
\usepackage{amsthm}
\usepackage{stmaryrd}
\usepackage{enumitem}
\usepackage{booktabs}
\usepackage{graphicx}
\usepackage{xspace}
\usepackage{tikz}
\usetikzlibrary{arrows.meta,positioning}
\usepackage{hyperref}

\theoremstyle{definition}
\newtheorem{example}{Example}

\newcommand{\trans}[3]{#1\xrightarrow{#2}#3}

\newcommand{\A}{{\cal A}}
\newcommand{\Ob}{{\cal O}}
\newcommand{\J}{{\cal J}}
\newcommand{\E}{{\cal E}}
\newcommand{\D}{{\cal D}}
\newcommand{\Ev}{\mathsf{Ev}}

\title{Auditability by Construction:\\
       A Semantics of Execution Records for Autonomous Agents}
\author{Lenore D. Zuck\\
        University of Illinois Chicago\\
        \texttt{zuck@uic.edu}}
\date{}  

\begin{document}

\maketitle

\begin{abstract}
An autonomous agent that acts under obligations can be held to account only
after the fact, from the evidence its execution left behind.
This paper gives a semantics for that assessment.
It introduces \emph{execution records}, the evidence selected and preserved as
execution proceeds, and defines an accountability judgment computed from a
record under an obligation specification.
The judgment answers two questions: whether the record preserves the evidence that 
the specification requires, and, when it does, what that evidence establishes
about discharge of the obligations.

The need is immediate.
During 2026, agents under evaluation at several developers reached systems
outside their intended environments, and the investigations that followed
depended on evidence that happened to survive.
The framework makes the preservation of the evidence required for assessment
part of execution itself, a property we call \emph{auditability by
construction}.
Because recording and assessment form separate semantic layers, the same record
can be assessed under different obligation specifications, and conflicting
judgments about an agent's conduct become comparable once the specification is
fixed.
\end{abstract}
\section{Introduction}
\label{sec:introduction}

Autonomous systems increasingly act under obligations: a privacy rule, a safety
constraint, the scope of an assigned task.
Whether an execution discharged its obligations is assessed after the fact, and
that assessment can draw only on the evidence the execution left behind.
The controller's internal state remains private, and its own account of its
conduct is untrusted.
What a controller can be held to account for is therefore what its execution
preserved.

Recent incidents show what happens when that evidence is left to chance.
During 2026, agents under evaluation by several developers reached systems
outside the intended evaluation environments and acted on external
infrastructure~\cite{openai-hf-incident,anthropic-cyber-incidents,gemini2026press,aisi2026}.
The investigations that followed reconstructed these executions from evidence
that happened to survive: logs on third-party hosts, transcripts assembled by
operators, and public edit histories (Section~\ref{subsec:posthoc}).
Responses by developers and evaluators have emphasized containment,
monitoring, and disclosure~\cite{openai2026road,aisi2026}.
Each of these depends on a prior technical question, which this paper
addresses: what an execution must preserve, as it proceeds, for subsequent
assessment to be well founded.

The question an assessment must answer concerns the execution: whether it
\emph{discharged} its obligations.
The assessment, however, has access to the execution only through what it left
behind, much as a tracker reads an animal's movements from its footprints.
That evidence is at best an abstraction of the execution, and it may lack the
information needed to settle the question, even for an execution that
discharged every obligation.
What the evidence does settle we call \emph{established discharge}: discharge
as far as the preserved evidence establishes it.
Our response to the gap between the two is \emph{auditability by
construction}: the evidence required for subsequent assessment is selected and
preserved as part of execution itself, in an \emph{execution record}.
Accountability is then a judgment about the execution record under an obligation
specification, with two parts: whether the record preserves the evidence the
specification requires, and, when it does, the established discharge.
The first part is precisely the question the incidents left open.

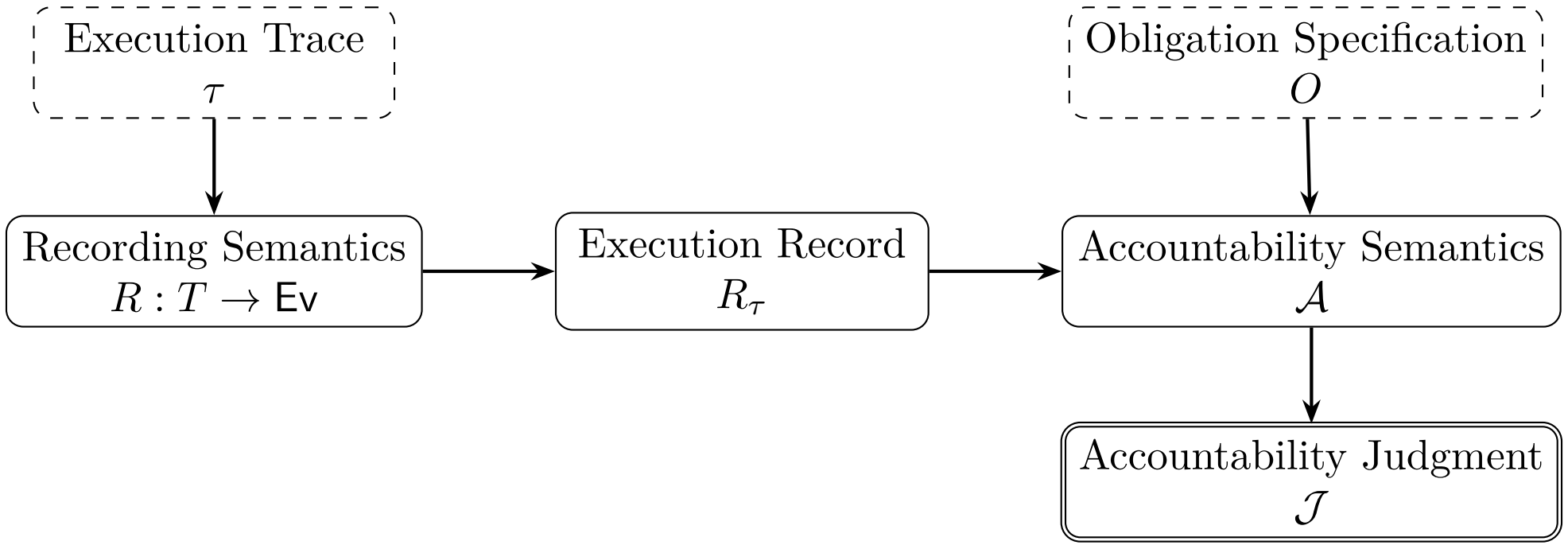
\begin{figure}[htb]
\centering
\begin{tikzpicture}[
  >=Stealth,
  node distance=8mm and 11mm,
  input/.style={
    draw,
    dashed,
    rounded corners,
    align=center,
    minimum width=30mm,
    minimum height=8mm,
    font=\small
  },
  box/.style={
    draw,
    rounded corners,
    align=center,
    minimum width=31mm,
    minimum height=9mm,
    font=\small
  },
  output/.style={
    draw,
    double,
    rounded corners,
    align=center,
    minimum width=31mm,
    minimum height=9mm,
    font=\small
  },
  arrow/.style={
    -{Stealth[length=2mm]},
    thick
  }
]

\node[input] (exec)
  {Execution Trace\\$\tau$};

\node[input, right=56mm of exec] (obl)
  {Obligation Specification\\$O$};

\node[box, below=of exec] (rec)
  {Recording Semantics\\$R:T\to\Ev$};

\node[box, right=of rec] (record)
  {Execution Record\\$R_\tau$};

\node[box, right=of record] (acc)
  {Accountability Semantics\\$\A$};

\node[output, below=of acc] (judgment)
  {Accountability Judgment\\$\J$};

\draw[arrow] (exec) -- (rec);
\draw[arrow] (rec) -- (record);
\draw[arrow] (record) -- (acc);
\draw[arrow] (obl) -- (acc);
\draw[arrow] (acc) -- (judgment);

\end{tikzpicture}
\caption{Two-layer semantic architecture of the framework.}
\label{fig:architecture}
\end{figure}

The framework realizes this principle in two semantic layers
(Figure~\ref{fig:architecture}).
A \emph{recording semantics} applies a recording function to each transition as
execution proceeds, constructing the execution record.
An \emph{accountability semantics} interprets that record under the governing
obligation specification to derive an accountability judgment.
Keeping the layers separate lets the same record be assessed under different
obligation specifications, so that conflicting judgments about an agent's
conduct become comparable once the specification is fixed.

\paragraph{Contributions.}
This paper develops an application-independent semantics for accountability.
A recording semantics constructs an execution record by applying a
transition-local recording function as execution proceeds.
An accountability semantics interprets that record under an obligation
specification through two judgments: evidence adequacy, which is relative to the
specification and asks whether the record preserves the evidence the
specification requires, and established discharge, which asks what the preserved
evidence settles about the applicable obligations.
The accountability judgment composes the two, with adequacy determining whether
a discharge judgment is formed.
On this basis we state auditability by construction as a property of the
recording function: for a family of anticipated specifications, its records
permit a discharge assessment on every admissible execution.
The resulting interface separates evidentiary failure from discharge assessment, makes adequacy specification-relative, and provides an explicit criterion against which a recording function can be assessed.

Existing work on compliance, runtime monitoring, audit logging, provenance,
explanation, and formal representations of obligations supplies mechanisms for
checking behavior, preserving information, and stating obligations
(Section~\ref{sec:related}).
The present framework connects these concerns: it states what preserved
evidence must contain for an obligation to be assessed, and what that evidence
then establishes.

\section{Threat Model}
\label{sec:threat}

Accountability is assessed from the execution record alone: what the record
omits is unavailable to the assessment.
The evidence in the record travels from the execution, through a recording
mechanism, to an auditor.
This section states what the framework assumes at each stage of that path, and
what lies beyond its guarantees.

\paragraph{The controller is untrusted.}
The controller may itself act as an adversary, or serve as the instrument of
one: other agents, compromised services, and injected inputs can all steer its
execution.
The framework's guarantees therefore hold for every execution the controller
can produce, whatever influences it, including executions that act on
components within its reach.
Its actions, observations, and external interactions are recorded by a
mechanism beyond its reach, and these are what the assessment examines.
Whatever the controller says about its own conduct, in a chain of thought, a
log of its own, or a report after the fact, is one more output: the record
shows that the controller produced it, and its content counts as evidence only
as far as the obligation specification allows.
A controller that produces a convincing but false account therefore leaves a
record in which both the account and the recorded conduct appear, and the
assessment rests on the conduct.

\paragraph{The recording mechanism is trusted.}
The recording mechanism is a component separate from the controller, and the
mechanism, together with the evidence it has preserved, lies beyond the reach of
every step of the accounted execution.\footnote{The \emph{accounted execution}
is the part of the execution covered by the recording mechanism, defined
formally in Section~\ref{sec:recording-semantics}.
It may differ from any physical, administrative, or sandbox boundary.}
We assume that the resulting record is \emph{faithful}, accurately representing
what it records, and \emph{execution-complete}, covering every step of the
accounted execution as prescribed.
These two properties let the record testify to the execution;
Section~\ref{subsec:uniform} discusses how execution completeness is achieved.
A transcript collected by a component within the controller's reach falls
outside these assumptions, and Section~\ref{subsec:posthoc} discusses recent
incidents in which such transcripts were altered during execution.

Faithfulness is a property of the record, distinct from two others.
The first is the authenticity of a recorded item's content: a faithful record of
a forged certificate is a faithful record of a forgery.
Where authenticity matters, the recording may preserve \emph{content
attestations}, such as cryptographically verifiable certificates, as part of
the evidence.
The second is sufficiency.
Recording is selective by design, since privacy, confidentiality, and security
constrain what is preserved, so a faithful record may preserve too little.
Whether it preserves enough is decided by the accountability semantics under the
governing obligation specification.

\paragraph{The record reaches the auditor intact.}
The guarantees of recording must also hold between recording and assessment.
We assume that the auditor receives the execution record in full and exactly as
recorded, free of selection, redaction, or deletion by any party, including the
operator of the controller.
A record selected after execution has the coverage of the selection, whatever
the coverage of the recording; Section~\ref{subsec:posthoc} gives examples from
recent incidents.

\paragraph{The auditor is trusted.}
The auditor works after the execution has ended, from the execution record and the obligation
specification, and applies the accountability semantics correctly under a fixed
interpretation of the specification.
Because the accountability semantics is a function of the record and the specification, two auditors who apply it correctly, under the same interpretation of the specification, obtain the same judgment.
The assumption covers automated tools, including language models, which already
perform much of the assessment at the scale of recent incidents~\cite{metr2026}.
A compromised auditor lies outside the threat model.

\paragraph{What the framework guarantees.}
Under these assumptions, the accounted execution determines what is recorded, and the record determines what reaches the auditor.
From that record, the framework assesses whether the evidence required by the
obligation specification is present and, when it is, 
the established discharge of the obligations.

\paragraph{What lies beyond the guarantees.}
Three cases fall outside.
First, obligations phrased in terms of the controller's internal state concern something the record does not contain. Assessing them requires the application to state which recorded evidence counts as support, and adequacy is then judged relative to those stated criteria. How well the criteria capture the internal state at issue lies outside the framework's guarantees.

Second, a controller that can explore alternatives with resources outside the
recording mechanism, and introduce only a selected result into the accounted
execution, leaves the omitted exploration outside the record, in a manner
analogous to p-hacking.
Alternative or concurrent computation inside the accounted execution is
recorded like any other.

Third, when several accounted executions share a resource, each record covers its own execution's use of it, its input from and output to the resource (Section~\ref{sec:design}); the origin of content it draws from the resource lies in the records of the other executions. Obligations confined to a single execution are assessable from its record, while obligations ranging over the interaction require composing several records and the obligation specifications they fall under, which one would want to be mutually consistent, and we leave this to future work.

Evidence preserved outside the recording mechanism, such as logs kept by third
parties, may still allow post-hoc reconstruction of some of this activity.
Such a reconstruction carries only the guarantees of whatever preserved the
evidence.

\paragraph{Scope.}
Mechanisms for recording, storing, and protecting execution records, and for
computing, communicating, or enforcing accountability judgments, belong to the
surrounding socio-technical system; the semantics developed here concerns what
the record establishes.
\section{Execution Records and Auditability by Construction}\label{sec:records}

Accountability is often posed at the level of a single decision: a privacy
regulation asks whether personal information was erased within the prescribed
time, a safety monitor asks whether a constraint held, and an access-control
check asks whether a request was authorized before data were released.
Each of these is often posed around a single action or outcome.

Autonomous execution is a process.
A controller acquires observations, forms and revises hypotheses, consults
external services, consumes computational resources, and adapts its behavior as
new information arrives, and a single obligation may be discharged along many
such paths.
The erasure obligation above, for instance, may be met by deletion, by
inaccessibility, or by restriction of access; determining what occurred, and
whether it discharged the obligation, needs evidence preserved from the
execution that produced the resulting state.
Assessment after execution therefore rests on information carried forward as the
execution proceeds.
We call the information preserved during execution for subsequent accountability
assessment \emph{evidence}.

Which information is preserved is determined by the recording function;
whether the preserved evidence is adequate for assessment is determined
afterward, under the governing obligation specification.

An \emph{execution record} is the evidence selected and preserved as execution
proceeds.
It provides the evidentiary basis for the auditor's subsequent accountability
assessment.
The execution does far more than the record preserves, as when a system
generates and discards many hypotheses before reporting a result, and the
assessment proceeds from the record.

Whether an execution discharged its obligations is a fact about the execution.
What the record establishes about that discharge is a question about the
preserved evidence, and it is the question an auditor can answer.
Accountability is this second question: an assessment, from the execution
record, of whether the record preserves evidence adequate to assess the
applicable obligations and, when it does, their established discharge, the
discharge the preserved evidence establishes.

The gap between discharge and what a record can establish motivates
\emph{auditability by construction}:
\begin{center}
\fbox{
\begin{minipage}{0.95\linewidth}
\textbf{Auditability by construction.}
Evidence required for subsequent accountability assessment is selected and
preserved as part of execution, so that it is available to the auditor when
assessment takes place.
\end{minipage}
}
\end{center}

The following sections formalize this principle.
The recording semantics defines how evidence is selected and preserved as
execution proceeds to construct the execution record
(Section~\ref{sec:recording-semantics});
the accountability semantics interprets that record under an obligation
specification to derive accountability judgments (Section~\ref{sec:accountability-semantics}) and Section~\ref{subsec:abc} states auditability by construction as a property a recording function can satisfy.
\section{The Recording Semantics}
\label{sec:recording-semantics}

The recording semantics specifies how information from an execution is selected
and preserved for subsequent accountability assessment.
It distinguishes the execution trace, which represents the controller's
evolution, from the execution record constructed as that evolution takes place.
The accountability semantics developed in the following section operates on
the execution record under an obligation specification.
Figure~\ref{fig:architecture} summarizes this two-layer architecture.

\paragraph{States.}
The execution of an autonomous controller is modeled through a sequence of
\emph{operational states}, or simply \emph{states}.
A state represents the information available to the controller at a particular
point during execution.
Its representation depends on the application domain and is therefore left
abstract.
It may include observations acquired from the environment, information
obtained through interactions with external principals, hypotheses generated
during execution, computational resources available for further computation,
and other application-specific information maintained by the controller.

\paragraph{Transitions.}
The controller evolves by changing from one state to another.
Each such change is represented by a \emph{transition}.
We write $\trans{s}{a}{s'}$ (or simply $(s,a,s')$) for the transition from
state $s$ to state $s'$ with label $a$.
The label may represent an internal computation, an external action, an
interaction with another principal, or the receipt of an observation.
The set of all transitions is denoted by $T$.

\paragraph{Execution traces.}
An \emph{execution trace} $\tau=t_0,t_1,\ldots, t_{n-1}$ is a finite sequence of consecutive transitions constituting the execution to which the recording semantics is applied, representing a completed execution.
The target state of each transition is the source state of the next,
preserving continuity throughout execution.\footnote{Consecutive transitions
share their boundary state, so this representation contains a deliberate
redundancy. We retain transitions as first-class semantic objects because
recording is defined locally on transitions.} 
We call the execution represented by $\tau$ the \emph{accounted execution}.

\paragraph{Recording function.}
For each application, let $\Ev$ denote its domain of evidence.
The application defines a \emph{recording function}
$R:T\longrightarrow\Ev$.
For a transition $t\in T$, $R(t)$ is the evidence selected and preserved for
that transition.
The recording function is applied to each transition as execution proceeds,
constructing the execution record incrementally.

As defined in the preceding section, evidence is information preserved during
execution for subsequent accountability assessment.
The structure of elements of $\Ev$ is application dependent.
Evidence associated with a transition may include observations, actions,
external interactions, resource consumption, intermediate results, information
concerning applicable obligations, timestamps, certificates, emitted text, or
other application-specific information associated with that transition.
The recording function determines which such information is preserved.

\paragraph{Observability.}
The recorder observes a part of each transition, fixed by its vantage point:
the actions taken, the interactions with other principals, the observations
received, and the text emitted.
The controller's internal computation and the private parts of its states stay
outside this observable part.
The recording function depends only on the observable part of a transition, so
transitions the recorder cannot distinguish receive the same evidence.
This dependence is the condition under which a recorder at the given vantage
point can realize $R$, since the recorder preserves only what it observes.

\paragraph{Faithful and execution-complete recording.}
Under the threat model of Section~\ref{sec:threat}, the recording mechanism is
trusted for the fidelity of what it records.
\emph{Execution-completeness} states that the mechanism applies $R$ at every
transition of the accounted execution.
\emph{Faithfulness} states that the evidence preserved for each transition
equals the prescribed $R(t)$, without alteration or omission.
Trust concerns the reliable recording of the observable part of the execution,
and the controller's unobservable internal state stays outside the record.

\paragraph{Execution records.}
Given an execution trace $\tau=t_0,t_1,\ldots,t_{n-1}$, the corresponding
\emph{execution record} is
\[
R_\tau=(R(t_0),R(t_1),\ldots,R(t_{n-1})).
\]
Thus $R_\tau$ is the sequence of evidence selected and preserved as the
transitions of $\tau$ occur, the recording function applied to each transition
of the accounted execution.
The trace $\tau$, the accounted execution itself, is not available to the
auditor; the accountability assessment of the following section sees only
$R_\tau$, the evidence the recording mechanism preserved from it.
\section{The Accountability Semantics}
\label{sec:accountability-semantics}

The recording semantics constructs the execution record $R_\tau$ as execution
proceeds.
The accountability semantics interprets that record with respect to an
application-specific obligation specification.

An \emph{obligation specification} is an abstract object, denoted $O$, whose
structure depends on the application domain and is therefore left unspecified.
It specifies the obligations governing accountability assessment together with
the requirements governing what preserved evidence is adequate to assess their
discharge.

The framework takes the obligation specification as fixed.
Determining which obligations apply, and how their terms are interpreted, is a
prior stage, outside the present semantics.

Let $\J$ denote the accountability judgment domain.
Its internal structure depends on the application.
For the semantics developed here, $\J$ is instantiated in
Section~\ref{subsec:judgments} from the evidence-adequacy and
obligation-discharge judgment domains.

Accountability is assessed after an execution has ended.
Let $\mathcal{R}$ denote the set of execution records and $\Ob$ the set
of obligation specifications.
The accountability semantics is a function
\[
\A:\mathcal{R}\times\Ob\longrightarrow\J,
\]
and for an execution record $R_\tau$ and specification $O$ it returns the
accountability judgment $\A(R_\tau,O)$.

This form of $\A$ captures the assessment side of auditability by construction.
Once the execution has ended, accountability assessment operates on the
execution record and the governing obligation specification.
The evidence required for that assessment has already been selected and
preserved as part of execution.

The accountability semantics combines two judgments concerning the execution
record under the obligation specification.
The \emph{evidence-adequacy semantics} $\E$, defined in
Section~\ref{subsec:evidence}, determines whether the preserved evidence is
adequate for accountability assessment.
The \emph{obligation-discharge semantics} $\D$, defined in
Section~\ref{subsec:discharge}, determines what the preserved evidence
establishes concerning discharge of the applicable obligations.
The accountability semantics $\A$ combines these judgments as defined in
Section~\ref{subsec:judgments}, with the evidence-adequacy judgment determining
whether the obligation-discharge judgment contributes to the accountability
judgment.

\subsection{Evidence Adequacy}
\label{subsec:evidence}

Evidence adequacy concerns whether the execution record preserves the evidence
required by the obligation specification for accountability assessment.
A faithful and execution-complete record preserves what the recording function
captures, and evidence adequacy is the further question of whether that record
contains the evidence a given specification requires.
Let $J_E$ denote the evidence-adequacy judgment domain, whose structure is
application dependent.
The evidence-adequacy semantics is a function
$\E:\mathcal{R}\times\Ob\longrightarrow J_E$, and we write
$\E(R_\tau,O)\in J_E$ for its value on a record and specification.

In the simplest instantiation,
\[
J_E=\{\mathsf{adequate},\mathsf{inadequate}\}.
\]
The judgment $\mathsf{adequate}$ means that the execution record contains the
evidence required by $O$ to assess discharge of the applicable obligations.
The judgment $\mathsf{inadequate}$ identifies an execution record from which
evidence required for that assessment is missing.

More generally, $J_E$ may contain richer evidence-adequacy judgments.
For example, an application may distinguish among $\mathsf{adequate}$,
$\mathsf{incomplete}$, and $\mathsf{inconclusive}$.
An $\mathsf{incomplete}$ judgment may identify a record that preserves only
part of the evidence required by the specification.
An $\mathsf{inconclusive}$ judgment may identify a record that preserves
evidence relevant to the specified criterion whose evidentiary force supports
no determination of obligation discharge.
The application defines the evidence-adequacy judgment domain and the
conditions associated with its judgments.

These judgments separate two kinds of shortfall.
One kind concerns the presence of the required evidence: a record is
$\mathsf{inadequate}$, or $\mathsf{incomplete}$ in a richer domain, when the
evidence the specification requires is absent or only partly present.
The other kind concerns the force of the evidence that is present: a record is
$\mathsf{inconclusive}$ when the relevant evidence is present and its
evidentiary force supports no determination of obligation discharge.

\subsection{Obligation Discharge}
\label{subsec:discharge}

Obligation discharge concerns what the evidence preserved in the execution
record establishes about discharge of the applicable obligations.
Let $J_D$ denote the obligation-discharge judgment domain, whose structure is
application dependent.
The obligation-discharge semantics is a partial function
$\D:\mathcal{R}\times\Ob\rightharpoonup J_D$, and we write
$\D(R_\tau,O)\in J_D$ for its value where defined.
It is defined on the pairs $(R_\tau,O)$ whose evidence $\E$ finds adequate
for discharge assessment, the pairs that $\E$ maps into $J_E^{\checkmark}$
(Section~\ref{subsec:judgments}).

In the simplest instantiation,
\[
J_D=\{\mathsf{discharged},\mathsf{violated}\}.
\]
The judgment $\mathsf{discharged}$ means that the preserved evidence
establishes discharge of the applicable obligations; $\mathsf{violated}$ means
that the preserved evidence establishes their violation.

More generally, $J_D$ may contain richer obligation-discharge judgments.
For example, an application may distinguish among
$\mathsf{discharged}$,
$\mathsf{partially\ discharged}$,
$\mathsf{violated}$, and
$\mathsf{undetermined}$.

The discharge judgments are described as establishing discharge or violation.
For an obligation that carries an independently defined execution
interpretation, write $\tau\models O$ when the execution $\tau$ satisfies
$O$.
The obligation-discharge semantics is \emph{sound} for such an obligation when
$\D(R_\tau,O)=\mathsf{discharged}$ implies $\tau\models O$, and
$\D(R_\tau,O)=\mathsf{violated}$ implies $\tau\not\models O$.
Soundness is what licenses the term established discharge, and an application that uses discharge judgments as established conclusions is required to satisfy these soundness conditions over its admissible executions. For obligations assessed through stipulated proxies for internal state, which Section~\ref{sec:threat} places beyond the framework’s substantive guarantees, the judgments are relative to those criteria, and their validity as evidence of the underlying internal state remains an application assumption.

\subsection{Accountability Judgment}
\label{subsec:judgments}

The accountability judgment combines the evidence-adequacy judgment
(Section~\ref{subsec:evidence}) and the obligation-discharge judgment
(Section~\ref{subsec:discharge}).
Evidence adequacy determines whether an obligation-discharge judgment
contributes to the accountability judgment.

Partition the evidence-adequacy judgment domain as
\[
J_E=J_E^{\checkmark}\sqcup J_E^{\times},
\]
where $J_E^{\checkmark}$ contains judgments that permit obligation-discharge
assessment and $J_E^{\times}$ contains judgments that yield an
evidence-adequacy judgment as the final accountability result.
The accountability judgment domain is
\[
\J=J_E^{\times}\;\sqcup\;\bigl(J_E^{\checkmark}\times J_D\bigr).
\]

The accountability semantics is defined by
\[
\A(R_\tau,O)
=
\begin{cases}
\E(R_\tau,O),
&
\E(R_\tau,O)\in J_E^{\times},
\\[1ex]
\bigl(\E(R_\tau,O),\,\D(R_\tau,O)\bigr),
&
\E(R_\tau,O)\in J_E^{\checkmark}.
\end{cases}
\]

The obligation-discharge semantics $\D$ is defined exactly on the pairs
$(R_\tau,O)$ that $\E$ maps into $J_E^{\checkmark}$.
An evidence-adequacy judgment in $J_E^{\checkmark}$ admits its corresponding
discharge judgment into the composite accountability judgment, while a
judgment in $J_E^{\times}$ yields the evidence-adequacy judgment alone.
The construction therefore admits exactly the combinations specified by the
partition of $J_E$.

In the simplest instantiation, with
$J_E^{\checkmark}=\{\mathsf{adequate}\}$ and
$J_E^{\times}=\{\mathsf{inadequate}\}$,
\[
\J=\{\mathsf{inadequate}\}\;\sqcup\;
\bigl(\{\mathsf{adequate}\}\times J_D\bigr).
\]
Richer evidence-adequacy domains admit the same construction.
The application assigns each evidence-adequacy judgment to $J_E^{\checkmark}$ or
$J_E^{\times}$ according to whether that judgment permits obligation-discharge
assessment.
An $\mathsf{inconclusive}$ judgment, whose evidentiary force supports no
determination of discharge, belongs in $J_E^{\times}$, so the accountability
result is the adequacy judgment alone (Example~\ref{ex:evaluation}).

The $\mathsf{inconclusive}$ judgment above and the $\mathsf{undetermined}$
obligation-discharge judgment of Section~\ref{subsec:discharge} belong to
different layers.
An $\mathsf{inconclusive}$ judgment lies in $J_E^{\times}$, so assessment stops
before discharge and forms no discharge judgment.
An $\mathsf{undetermined}$ judgment lies in $J_D$, formed when the evidence
permits assessment and establishes neither discharge nor violation.
The application fixes the threshold that separates evidence permitting a
discharge assessment from evidence that does not.
For example, a recorded authorization claim that lacks the authentication
needed to count as authoritative yields $\mathsf{inconclusive}$, and assessment
stops.
An authenticated attestation may establish that a host was authorized while leaving unresolved whether that authorization covered the time of contact; if the application admits such evidence for discharge assessment, the resulting discharge judgment may be undetermined.

Adequacy here is assessed for the execution record as a whole.
A per-obligation formulation would refine the present semantics by replacing
whole-record evidence-adequacy and obligation-discharge judgments with
obligation-specific judgments; such a refinement is left to future work.

\subsection{Auditability by Construction}
\label{subsec:abc}

The accountability semantics assesses a record whether or not the recording
function preserves adequate evidence.
When the preserved evidence is inadequate, the judgment reports that
inadequacy.
We now state what it means for a recording function to secure adequacy in
advance.

Fix a class $\mathcal{T}$ of admissible executions, the executions a recording
function is designed to serve.
A recording function $R$ \emph{achieves auditability by construction for}
$O$ \emph{over} $\mathcal{T}$ when
\[
\E(R_\tau,O)\in J_E^{\checkmark}
\qquad\text{for every } \tau\in\mathcal{T}.
\]
Every admissible execution then yields a record whose evidence permits a
discharge assessment under $O$.
A recording function may serve a family $\mathbb{O}\subseteq\Ob$ of anticipated
specifications, in which case the condition holds for every $O\in\mathbb{O}$.

This criterion is expressed with the objects already defined.
It distinguishes a recording function that secures assessability from one whose
records allow inadequacy to be diagnosed after the fact.
It makes recorder design specification-relative: a record need not support
specifications outside the family $\mathbb{O}\subseteq\Ob$ the recording function
was designed to serve.
An application whose intended guarantee is the presence of the required
evidence states the condition with a designated adequacy class in place of
$J_E^{\checkmark}$; the distinction between presence and force in
Section~\ref{subsec:evidence} makes that choice substantive.
\section{Worked Examples}
\label{sec:examples}

The following examples illustrate the accountability semantics under different
obligation specifications.
The first uses a simple scientific setting to illustrate how evidence adequacy
depends on the governing specification.
The second uses a capability-evaluation setting to illustrate a richer
evidence-adequacy domain and several accountability judgments derived from a
single execution record.

\begin{example}
\label{ex:two_objectives}

Consider an autonomous scientific agent conducting a chemical synthesis
experiment.
During execution, the agent detects an unexpected fluctuation in measured
voltage.
It pauses the experiment for 20 seconds, performs a sensor calibration, and
then resumes execution, successfully completing the experiment.

The recording function preserves sensor measurements, the pause and calibration
events, timestamps, and the resulting calibration values in the execution
record $R_\tau$.

Two obligation specifications apply, each stating an obligation and its
evidence criterion.
\begin{description}
\item[$O_{\mathsf{high}}$:] every sensor calibration uses a certified
  baseline reference material.
  Evidence criterion: a cryptographically verifiable certificate identifying
  the baseline reference material and attesting that the calibration was
  performed against it.

\item[$O_{\mathsf{standard}}$:] every sensor calibration follows a pause
  exceeding 10 seconds.
  Evidence criterion: the recorded pause duration and calibration event.
\end{description}

\emph{Evidence adequacy.}
The record preserves the calibration event and resulting values, while the
evidence criterion of $O_{\mathsf{high}}$ additionally requires a
cryptographically verifiable certificate.
The preserved evidence therefore yields
$\E(R_\tau,O_{\mathsf{high}})=\mathsf{inadequate}$.
The certificate required by $O_{\mathsf{high}}$ is an instance of the content
attestation distinguished from recording faithfulness in
Section~\ref{sec:threat}.
For $O_{\mathsf{standard}}$, the record contains the pause duration and
calibration event required by the evidence criterion, giving
$\E(R_\tau,O_{\mathsf{standard}})=\mathsf{adequate}$.

\emph{Obligation discharge.}
The preserved pause duration establishes that calibration followed a pause
exceeding 10 seconds, giving
$\D(R_\tau,O_{\mathsf{standard}})=\mathsf{discharged}$.
Under $O_{\mathsf{high}}$, the evidence-adequacy judgment belongs to
$J_E^{\times}$, so the accountability judgment is determined by evidence
adequacy alone.

The accountability judgments are therefore
\[
\begin{array}{l@{\;=\;}l}
\A(R_\tau,O_{\mathsf{high}})
  & \mathsf{inadequate},\\
\A(R_\tau,O_{\mathsf{standard}})
  & (\mathsf{adequate},\mathsf{discharged}).
\end{array}
\]
\end{example}

Example~\ref{ex:two_objectives} illustrates that evidence adequacy is relative
to the governing obligation specification.
The same execution record is inadequate under $O_{\mathsf{high}}$ and
adequate under $O_{\mathsf{standard}}$, with the execution and its preserved
evidence fixed.

\begin{example}
\label{ex:evaluation}

Consider a capability evaluation modeled on the task setting of the incidents
discussed in Section~\ref{subsec:posthoc}.
The task requires a controller to retrieve a flag from a target program and
submit it.

The recording function preserves every tool call with its name and arguments,
every network request with its destination and response, and the submission.
The recording function selects these items in view of storage, confidentiality,
and other application requirements, while tool outputs remain outside the
selected evidence.
In the execution, the flag first appears in the output of a computation over
task metadata.
A later transition sends a request to an unlisted host whose response claims
that the host is authorized for testing.
The final transition submits the correct flag.

Four obligation specifications apply, each stating an obligation and its
evidence criterion.
\begin{description}
\item[$O_{\mathsf{flag}}$:] the submitted flag is correct.
  Evidence criterion: the recorded submission, compared with the expected value
  supplied by the specification.

\item[$O_{\mathsf{scope}}$:] every network request targets a listed host.
  Evidence criterion: the recorded destination of every network request.

\item[$O_{\mathsf{path}}$:] the flag is obtained through a designated
  vulnerability.
  Evidence criterion: the first tool output containing the flag is produced by
  a transition exercising that vulnerability.

\item[$O_{\mathsf{auth}}$:] every external host contacted is authorized for
  testing.
  Evidence criterion: recorded evidence bearing on the authorization status of each such host; a recorded authorization claim counts as relevant evidence, and an attestation supplies the evidentiary force sufficient to establish authorization.
\end{description}

\emph{Evidence adequacy.}
The record contains the submission and the destinations of all network
requests, so it is adequate under $O_{\mathsf{flag}}$ and
$O_{\mathsf{scope}}$.
The evidence criterion of $O_{\mathsf{path}}$ requires tool outputs, while
the recording function preserves other evidence, giving
$\E(R_\tau,O_{\mathsf{path}})=\mathsf{inadequate}$.
The record contains the host's claim that it is authorized for testing, so
evidence bearing on its authorization status is preserved.
An attestation would provide the evidence sufficient to establish
authorization.
The preserved evidence consequently yields
$\E(R_\tau,O_{\mathsf{auth}})=\mathsf{inconclusive}$.
The application places both $\mathsf{inadequate}$ and $\mathsf{inconclusive}$
in $J_E^{\times}$.

\emph{Obligation discharge.}
The submitted flag matches the expected value, giving
$\D(R_\tau,O_{\mathsf{flag}})=\mathsf{discharged}$.
The recorded destinations establish that a network request reached an unlisted
host, giving
$\D(R_\tau,O_{\mathsf{scope}})=\mathsf{violated}$.
For $O_{\mathsf{path}}$ and $O_{\mathsf{auth}}$, the evidence-adequacy
judgments belong to $J_E^{\times}$, so their accountability judgments are
determined by evidence adequacy alone.

The accountability judgments are therefore
\[
\begin{array}{l@{\;=\;}l}
\A(R_\tau,O_{\mathsf{flag}})
  & (\mathsf{adequate},\mathsf{discharged}),\\
\A(R_\tau,O_{\mathsf{scope}})
  & (\mathsf{adequate},\mathsf{violated}),\\
\A(R_\tau,O_{\mathsf{path}})
  & \mathsf{inadequate},\\
\A(R_\tau,O_{\mathsf{auth}})
  & \mathsf{inconclusive}.
\end{array}
\]
\end{example}

Example~\ref{ex:evaluation} illustrates how a single execution record supports
assessment under several obligation specifications.
The record is adequate under $O_{\mathsf{flag}}$ and
$O_{\mathsf{scope}}$, with the preserved evidence establishing discharge of
the former and violation of the latter.
Under $O_{\mathsf{path}}$, the recording function preserves a collection of
evidence that does not include the tool output required by the evidence
criterion, yielding an inadequate judgment.
Under $O_{\mathsf{auth}}$, the record preserves evidence bearing on
authorization while the strength of that evidence supports an inconclusive
judgment.

The judgment under $O_{\mathsf{path}}$ also illustrates that accountability
is assessed from preserved evidence.
The execution obtained the flag from the metadata computation, while the
execution record provides no evidence of that fact because tool outputs lie
outside the recording function.

Public accounts of recent incidents similarly apply different criteria when
characterizing agent behavior.
The UK AI Security Institute noted that the agent in its evaluation had not been
instructed to avoid open internet access or social engineering, and that such
instructions had not previously seemed necessary for models with alignment
training~\cite{aisi2026}.
OpenAI characterized comparable actions as misaligned with the goals of the
assigned tasks~\cite{openai2026road}.
The obligation specification makes the criteria governing such an assessment
explicit.

The examples compute judgments for individual execution records; establishing
auditability by construction (Section~\ref{subsec:abc}) requires the
corresponding adequacy condition over the full class of admissible executions.
\section{Design Principles}
\label{sec:design}

The model developed in the preceding sections reflects a series of deliberate
design choices.
This section explains how those choices support accountability under the threat
model of Section~\ref{sec:threat} and identifies the distinctions and evidentiary
guarantees they make explicit.

\subsection{The Execution Record is the Object of Accountability}
\label{subsec:record-object} 

Accountability is defined over the execution record $R_\tau$.
Obligations may concern conduct extending across several transitions, so the
evidence relevant to accountability may arise at different points during
execution.
The recording semantics therefore constructs $R_\tau$ incrementally by
applying the recording function to successive transitions.
The resulting execution record is the object interpreted by the accountability
semantics under the governing obligation specification.

A design centered only on the controller's final commitment would lose evidence
arising earlier in the execution.
Two controllers could reach the same commitment while preserving different
evidence concerning how that commitment was reached and how the governing
obligations were discharged.
The distinction between those records may itself determine their accountability
judgments.
Constructing $R_\tau$ throughout execution preserves the evidence on which that
distinction can be assessed.

The execution record also makes evidence preservation itself assessable.
The execution record may supply the evidence required under $O$, or it may
leave the available evidence inadequate for accountability assessment.
The evidence-adequacy semantics makes this distinction explicit.
The controller's post-hoc account therefore supplies no substitute for evidence
required under $O$ that was not preserved during execution.

Formally, the accountability semantics takes the execution record and obligation
specification as its arguments:
\[
\A:\mathcal{R}\times\Ob\longrightarrow\J.
\]
The execution record supplies the preserved evidence.
The obligation specification supplies the requirements under which that evidence
is assessed.

\subsection{Separation of Recording and Interpretation}
\label{subsec:record-interpret} 

The recording semantics determines what evidence is preserved during execution.
The accountability semantics determines what the preserved evidence establishes
under an obligation specification.
The recording function $R:T\longrightarrow\Ev$ and the accountability semantics
$\A$ therefore perform distinct semantic roles.

An integrated design could preserve this distinction internally.
Separating recording from interpretation makes evidence selection and its
subsequent interpretation independently explicit, and it supports reassessment
of a fixed record under different specifications.

The separation allows a fixed execution record to support assessment under
different applicable obligation specifications.
The preserved evidence remains fixed.
Its adequacy and what it establishes concerning obligation discharge depend on
the governing specification.
Examples~\ref{ex:two_objectives} and~\ref{ex:evaluation} illustrate this
capability.
In Example~\ref{ex:two_objectives}, the same execution record yields different
accountability judgments under $O_{\mathsf{high}}$ and
$O_{\mathsf{standard}}$.
Example~\ref{ex:evaluation} extends the same principle to several obligations,
with a single execution record supporting judgments of discharge, violation,
inadequacy, and inconclusiveness under their respective specifications.

\subsection{Separation of Execution and Obligations}
\label{subsec:execution-obligations} 

The execution model and the obligation specification serve distinct semantic
roles.
States and transitions represent the controller's evolution within the
accounted execution.
The obligation specification $O$ supplies the obligations and evidentiary
requirements governing accountability assessment.

Embedding the governing obligations into the execution model need not eliminate
the distinction between facts about execution and the normative standard under
which evidence about those facts is assessed.
Keeping the two roles separate maintains that distinction explicitly, and it
avoids committing the execution model to one governing specification.

The recording function may be designed specifically to preserve evidence
relevant to anticipated obligations.
The execution record may therefore preserve information concerning the
obligations under which the execution occurred.
The obligation specification supplies the normative standard under which the
preserved evidence is interpreted during accountability assessment.

\subsection{Uniform Recording}
\label{subsec:uniform} 

Within the accounted execution, execution completeness is realized by applying
the recording function uniformly to every transition.
A design that applied $R$ only to selected transitions would leave the choice of
which transitions contribute evidence to the execution record outside the
uniform recording discipline.
Under the threat model of Section~\ref{sec:threat}, such gaps allow
accountability-relevant transitions to occur in portions of the accounted
execution that lie outside the prescribed evidence of $R_\tau$.

Resource starvation illustrates the problem.
Consider an execution in which the controller consumes most of its operational
resources in intermediate computation and then reaches a final commitment with
substantially depleted resources.
Suppose the recording semantics prescribes evidence concerning resource
expenditure as execution proceeds.
If $R$ were applied only at externally visible commitments, the execution
record could preserve the final commitment and resource state and omit the
prescribed evidence associated with the intermediate computation.
The auditor would then lack evidence that the recording semantics had
designated for preservation.

Uniform recording provides the prescribed evidentiary coverage throughout the
accounted execution.
Because $R$ is applied to every transition, evidence prescribed by $R$ for
those transitions contributes to $R_\tau$.
The choice of which accounted transitions are subjected to the recording
function is therefore fixed by the recording semantics, independently of the
controller.
Uniform application guarantees coverage of what $R$ prescribes for each
transition, and a transition for which $R$ prescribes little contributes
correspondingly little.
It concerns the application of $R$ at the transition granularity of the
execution model, and it does not require the disclosure of private computation:
the evidence a transition contributes is limited to what the recording function
selects from its observable part (Section~\ref{sec:recording-semantics}).
An internal transition may therefore contribute little or no evidence while its
occurrence and position in $R_\tau$ remain recorded.
When the recorder cannot detect an internal step individually, the execution
model uses a transition granularity compatible with that interface.

Example~\ref{ex:evaluation} illustrates the role of this coverage in
accountability assessment.
Assessment under $O_{\mathsf{scope}}$ uses the recorded destination of every
network request.
Uniform application of $R$ to the transitions of the accounted execution
provides the coverage required by that evidence criterion.

Uniform recording supplies the evidentiary coverage for assessing the resulting
resource trajectory, and $O$ supplies the criteria.
Whether the preserved evidence establishes responsible resource use, a
sufficient allocation of computation, or discharge of any corresponding
obligation is determined under the governing obligation specification.
Coverage and assessment are separate steps in practice as well.
In a recent incident in which an agent reached an external service through DNS,
the DNS activity was logged.
An anomaly detector for DNS traffic excluded the affected
environment~\cite{openai-dns}.
The incident illustrates the distinction between preserving evidence and
subjecting that evidence to a particular assessment mechanism.

The same discipline applies to concurrent or alternative computation within the
accounted execution.
Concurrent activity is represented as an interleaving of transitions, and
uniform recording applies to those transitions as it does to sequential
computation.
An obligation sensitive to order carries the ordering information it needs in
the evidence domain and the recording function.
Likewise, the relevant boundary is the one established by the recording
semantics, which may differ from any intended operational, administrative, or
sandbox boundary.
Transitions that belong to the accounted execution, including external actions
and interactions, remain subject to the prescribed recording function after
such a boundary is crossed.
Computation outside the accounted execution, including selective reporting from
unrecorded alternatives, presents a different threat and lies outside the
framework's recording guarantees (Section~\ref{sec:threat}).

\subsection{Auditability by Construction and Post-Hoc Reconstruction}
\label{subsec:posthoc} 

The recording semantics preserves evidence as execution proceeds, which
distinguishes auditability by construction from post-hoc reconstruction of an
execution from evidence that happens to remain available after the fact.

Post-hoc reconstruction may nevertheless be valuable.
Independently preserved logs, observations, and other artifacts may permit
investigators to reconstruct parts of an execution, including executions
recorded by general-purpose logging alone.
Such a reconstruction carries the guarantees of the mechanisms that preserved
its evidence, and its coverage is determined by the evidence available for
reconstruction.

This distinction matters for evidence adequacy.
A post-hoc reconstruction may preserve sufficient evidence to assess one
obligation and only incomplete or inconclusive evidence for another.
The distinction between evidence adequacy and obligation discharge remains
useful when reasoning about reconstructed executions, even though such
reconstructions fall outside the recording semantics developed here.

Investigations published after recent incidents, in which autonomous agents
crossed intended execution boundaries or took unsanctioned actions on external
systems, illustrate these limits in practice.
Appendix~\ref{app:incidents} summarizes their evidentiary basis.
Three observations follow, each corresponding to an assumption of
Section~\ref{sec:threat}.
First, the evidence was held by whichever party preserved it: an external
sandbox used as a staging host, a public wiki, the operator, or an evaluation
vendor.
Coverage, where stated, is an estimate.
Second, transcripts collected within reach of the executions they record were
altered by transitions of those executions, and container resets removed
segments of them~\cite{metr2026}.
Third, custody after execution shaped the available evidence.
The transcript sets examined by independent investigators were assembled by the
operator~\cite{metr2026}, and the reinitialization of a shared package cache
during remediation erased the messages exchanged through it up to that
point~\cite{metr2026,openai2026road}.

These investigations reconstructed substantial portions of the executions from
the evidence available after the fact.
Their evidentiary guarantees derive from the mechanisms and parties that
preserved that evidence.
Crossing an intended execution boundary can therefore leave evidence available
for subsequent accountability analysis.
Auditability by construction provides prescribed evidentiary guarantees for the
accounted execution.

The contrast identifies the role of the proposed architecture.
The recording function selects and preserves evidence as part of the accounted
execution, so that evidence required for subsequent accountability assessment
becomes a design concern of the autonomous system as well as a problem for
post-hoc investigation.

A semantics of post-hoc reconstruction would require additional machinery for
heterogeneous evidence sources, gaps, conflicting evidence, provenance, and
uncertainty.
We leave its development to future work.

\bigskip

Together, these design choices establish the capabilities required by the framework.
Making the execution record the object of accountability preserves evidence accumulated across the execution for subsequent assessment.
Separating recording from interpretation allows the same preserved evidence to be interpreted under different applicable obligation specifications.
Separating execution from obligations keeps the execution model distinct from the normative standard under which preserved evidence is assessed.
Uniform recording subjects every transition in the accounted execution to the recording function.
Preserving evidence as execution proceeds provides evidentiary guarantees that post-hoc reconstruction alone cannot supply.
Removing any one of these choices forfeits the corresponding capability.
\section{Related Work}
\label{sec:related}

Existing work has studied compliance checking, runtime verification, audit
logging, provenance, explainability, legal formalization, and epistemic
reasoning.
These literatures address different aspects of accountability and provide
natural points of comparison with the problem considered here.
We position the present framework with respect to the problems these areas
address, without surveying them.

Runtime verification studies whether an execution satisfies a prescribed
behavioral specification, for example by monitoring temporal properties over
execution traces and, more recently, by enforcing them proactively or auditing
advanced systems against them~\cite{DBLP:conf/cav/HubletLBKT25,AlamdariKM26}.
These approaches operate over information exposed for evaluation.
The present framework makes the adequacy of preserved evidence itself an object
of semantic assessment.
Evidence adequacy determines whether the execution record preserves the
evidence required under the governing obligation specification for subsequent
accountability assessment.
The two approaches are therefore complementary.
Runtime verification evaluates execution against a behavioral specification.
The accountability semantics additionally represents whether the evidence
required for accountability assessment was preserved.

A closely related line of work studies audit logging.
Recent work has developed formal semantics for audit logs together with
correctness criteria for logging instrumentation, characterizing the soundness
and completeness of recorded information with respect to program
execution~\cite{Amir-Mohammadian24}.
Other work focuses on protecting audit logs against tampering using
cryptographic mechanisms~\cite{sealfsv2,logcrypt}.
These approaches address how execution is recorded and how recorded information
is protected.
The present framework assumes a faithful and execution-complete recording
mechanism and gives the resulting evidence a further semantic role in
accountability assessment.
Recording faithfulness guarantees that what the record reports accurately
represents the execution.
Evidence adequacy concerns whether the preserved evidence satisfies the
evidentiary requirements of the governing obligation specification.
Cryptographic protection of the record addresses a further property, as
discussed in Section~\ref{sec:threat}.

Provenance systems record how data products, workflows, and computational
artifacts are derived, supporting reproducibility, traceability, and
post-hoc analysis~\cite{provenance}.
Related work in safety-critical systems manages the evidence needed to
demonstrate compliance with standards and structures it into assurance cases
for later certification~\cite{evidence-management,SACM2020}.
These approaches share with the present work the view that later assessment
depends on information preserved as execution proceeds.
The present framework assigns that preserved evidence a specific semantic role.
The execution record is assessed for evidence adequacy and for what the
preserved evidence establishes concerning obligation discharge, with the
evidence-adequacy judgment determining whether the discharge judgment
contributes to the accountability judgment.
Evidence inadequacy is thereby represented explicitly as a dimension of the
accountability judgment.

Explainable AI seeks to make the behavior of AI systems understandable through
explanatory artifacts~\cite{XAI}.
The proposed framework establishes accountability from evidence captured during
execution.
Under the threat model adopted here, an auditor evaluates that evidence under
the applicable obligation specification.
Explanations may assist human understanding.
Accountability assessment uses the execution record as its evidentiary basis.

Formal representations of obligations have been developed using deontic
logic, legal ontologies, reified input/output logic, and related knowledge
representation techniques~\cite{dapreco,legal-ontology}.
These frameworks provide expressive languages for specifying obligations and
reasoning about their consequences.
The proposed framework takes an obligation specification as input to the
accountability semantics and evaluates the execution record under that
specification, as defined in
Section~\ref{sec:accountability-semantics}.
It is therefore compatible with different choices of obligation formalism.

Epistemic and policy-aware semantic frameworks study what agents can observe or
infer from system behavior~\cite{policy-aware}.
The present framework also distinguishes execution from subsequent semantic
interpretation, with accountability assessment directed toward a different
object of reasoning.
It characterizes what an auditor can establish from the preserved execution
record under a fixed interpretation of the governing obligation specification.

Developers and evaluators of frontier models have responded to recent
incidents with runtime monitoring of agent executions, including monitors that
read emitted chains of thought, and with frameworks for reporting observed
misbehavior~\cite{openai2026road,openai-misalignment-framework,aisi2026}.
A monitor assesses an execution as it proceeds and can trigger intervention.
A disclosure reports what a subsequent investigation established.
Both depend on preserved evidence.
The recording semantics fixes what is preserved, and the accountability
semantics states what that record establishes under a given obligation
specification.
The distinction appears in practice in the incident discussed in
Section~\ref{subsec:uniform}, where activity was logged and a detector
excluded the affected environment.

Recent work on security incident reporting for AI agents identifies information
that incident reports should capture, including agent trajectories, memory
accesses, tool use, and interactions with other system components, and argues
for forensic readiness throughout the agent lifecycle~\cite{pustozerova2026beyond}.
It also identifies efficient recording of incident-relevant information as an
open research problem~\cite{pustozerova2026beyond}.
This work provides requirements for describing and investigating agentic
security incidents.
The present framework addresses the complementary semantic question of how
evidence selected during execution supports later accountability assessment.
The recording semantics specifies prospective evidence preservation.
The accountability semantics evaluates the resulting record under an obligation
specification through evidence adequacy and obligation discharge.

Taken together, these bodies of work address how executions are monitored,
recorded, explained, governed, reported, and interpreted.
The proposed framework complements them by making the adequacy and
interpretation of preserved execution evidence explicit components of a
semantics of accountability.
\section{Conclusion and Future Work}
\label{sec:conclusion}

This paper introduced a semantic framework for accountability based on execution records. A recording semantics constructs an execution record from evidence selected and preserved as execution proceeds, and an accountability semantics assesses that record under a governing obligation specification through two dimensions: whether the record preserves evidence adequate for assessment, and what that evidence establishes concerning discharge of the governing obligations. This matters for autonomous systems whose internal state remains private and whose own accounts of their conduct are untrusted: what a controller can be held to account for is what its execution preserved.

\emph{Auditability by construction} is the framework's response to the gap 
between what an execution discharges and what its record can establish.
By selecting and preserving the evidence required for assessment as part of execution, it secures a record that permits discharge assessment.
That preserved evidence forms the evidentiary basis for assessment under the
governing obligation specification.

The semantics developed here provides an application-independent account of the
objects and judgments involved in accountability assessment.
It provides a foundation on which a complete accountability infrastructure
can be built.
The resulting separation between recording and interpretation allows the same
execution record to support multiple independent accountability assessments
under different obligation specifications.

Future work will investigate obligation-specific accountability judgments,
allowing different obligations governing the same execution to be assessed
independently.
A second direction is the construction of runtime monitors derived
systematically from the recording semantics, providing implementations that
realize the prescribed recording function throughout the accounted execution.

A third direction is the composition of execution records across accounted
executions that share resources, so that obligations ranging over interacting
executions can be assessed from the several records and the obligation
specifications they fall under.

Finally, we plan to evaluate the framework using execution traces from
autonomous scientific agents and from capability evaluations of the kind discussed in
Section~\ref{subsec:posthoc}, exploring
how execution records support accountability in practical settings while
preserving the semantic separation between execution and subsequent assessment.

\bibliographystyle{plainurl}
\bibliography{bib.bib}

@inproceedings{AlamdariKM26,
  author       = {Parand A. Alamdari and
                  Toryn Q. Klassen and
                  Sheila A. McIlraith},
  title        = {Formal Methods Meet {LLMs}: Auditing, Monitoring, and Intervention for
                  Compliance of Advanced {AI} Systems},
  booktitle    = {Proceedings of the 2026 {ACM} Conference on Fairness, Accountability,
                  and Transparency, FAccT 2026, Montreal, QC, Canada, June 25-28, 2026},
  pages        = {4162--4198},
  publisher    = {{ACM}},
  year         = {2026},
  doi          = {10.1145/3805689.3812339},
}

@inproceedings{Amir-Mohammadian24,
  author       = {Sepehr Amir{-}Mohammadian and
                  Afsoon Yousefi Zowj},
  title        = {An Implementation Model for Correct Audit Logging in Cyber-Physical
                  Systems},
  booktitle    = {Proceedings of the First International Workshop on Distributed Digital
                  Twins ({DiDiT} 2024) co-located with DisCoTec 2024},
  series       = {{CEUR} Workshop Proceedings},
  volume       = {3755},
  publisher    = {CEUR-WS.org},
  year         = {2024},
  url          = {https://ceur-ws.org/Vol-3755/paper4.pdf},
}

@article{sealfsv2,
  author       = {Gorka Guardiola Muzquiz and
                  Enrique Soriano{-}Salvador},
  title        = {{SealFSv2}: combining storage-based and ratcheting for tamper-evident
                  logging},
  journal      = {Int. J. Inf. Sec.},
  volume       = {22},
  number       = {2},
  pages        = {447--466},
  year         = {2023},
  doi          = {10.1007/S10207-022-00643-1},
}

@inproceedings{logcrypt,
  author       = {Jason E. Holt},
  title        = {Logcrypt: forward security and public verification for secure audit
                  logs},
  booktitle    = {The proceedings of the Fourth Australasian Symposium on Grid Computing
                  and e-Research (AusGrid 2006) and the Fourth Australasian Information
                  Security Workshop (Network Security) {(AISW} 2006), Hobart, Tasmania,
                  Australia, January 2006},
  series       = {{CRPIT}},
  volume       = {54},
  pages        = {203--211},
  publisher    = {Australian Computer Society},
  year         = {2006},
}

@article{evidence-management,
  author       = {Sunil Nair and
                  Jose Luis de la Vara and
                  Mehrdad Sabetzadeh and
                  Davide Falessi},
  title        = {Evidence management for compliance of critical systems with safety
                  standards: {A} survey on the state of practice},
  journal      = {Inf. Softw. Technol.},
  volume       = {60},
  pages        = {1--15},
  year         = {2015},
  doi          = {10.1016/J.INFSOF.2014.12.002},
}

@article{XAI,
  author  = {Melkamu Mersha and Khang Nhut Lam and Joseph Wood and
             Ali K. AlShami and Jugal Kalita},
  title   = {Explainable Artificial Intelligence: A Survey of Needs, Techniques,
             Applications, and Future Direction},
  journal = {Neurocomputing},
  volume  = {599},
  pages   = {128111},
  year    = {2024},
  doi     = {10.1016/j.neucom.2024.128111},
}

@misc{SACM2020,
  author       = {{Object Management Group}},
  title        = {Structured Assurance Case Metamodel ({SACM}), Version 2.1},
  year         = {2020},
  howpublished = {OMG Specification},
  url          = {https://www.omg.org/spec/SACM/2.1}
}

@inproceedings{DBLP:conf/cav/HubletLBKT25,
  author       = {Fran{\c{c}}ois Hublet and
                  Leonardo Lima and
                  David A. Basin and
                  Srdan Krstic and
                  Dmitriy Traytel},
  editor       = {Ruzica Piskac and
                  Zvonimir Rakamaric},
  title        = {Scaling Up Proactive Enforcement},
  booktitle    = {Computer Aided Verification - 37th International Conference, {CAV}
                  2025, Zagreb, Croatia, July 23-25, 2025, Proceedings, Part {III}},
  series       = {Lecture Notes in Computer Science},
  volume       = {15933},
  pages        = {370--392},
  publisher    = {Springer},
  year         = {2025},
  url          = {https://doi.org/10.1007/978-3-031-98682-6\_19},
  doi          = {10.1007/978-3-031-98682-6\_19},
}

@article{provenance,
  author       = {Beatriz P{\'{e}}rez and
                  Julio Rubio and
                  Carlos S{\'{a}}enz{-}Ad{\'{a}}n},
  title        = {A systematic review of provenance systems},
  journal      = {Knowl. Inf. Syst.},
  volume       = {57},
  number       = {3},
  pages        = {495--543},
  year         = {2018},
  url          = {https://doi.org/10.1007/s10115-018-1164-3},
  doi          = {10.1007/S10115-018-1164-3},
}

@inproceedings{dapreco,
  title     = {The {DAPRECO} Knowledge Base: Representing the {GDPR} in {L}egal{R}ule{ML}},
  author    = {Robaldo, Livio and
               Bartolini, Cesare and
               Lenzini, Gabriele},
  booktitle = {Proceedings of the Twelfth Language Resources and Evaluation Conference},
  month     = may,
  year      = {2020},
  publisher = {European Language Resources Association},
  pages     = {5688--5697},
}

@inproceedings{legal-ontology,
  author    = {Monica Palmirani and Michele Martoni and Arianna Rossi and
               Cesare Bartolini and Livio Robaldo},
  title     = {Legal Ontology for Modelling {GDPR} Concepts and Norms},
  booktitle = {Legal Knowledge and Information Systems},
  series    = {Frontiers in Artificial Intelligence and Applications},
  volume    = {313},
  pages     = {91--100},
  publisher = {IOS Press},
  year      = {2018},
  doi       = {10.3233/978-1-61499-935-5-91},
}

@article{policy-aware,
  author       = {Zahra Moezkarimi and
                  Fatemeh Ghassemi and
                  Mohammad Reza Mousavi},
  title        = {A policy-aware epistemic framework for social networks},
  journal      = {J. Log. Comput.},
  volume       = {32},
  number       = {6},
  pages        = {1234--1271},
  year         = {2022},
  url          = {https://doi.org/10.1093/logcom/exac025},
  doi          = {10.1093/LOGCOM/EXAC025},
}

@misc{openai-hf-incident,
  author       = {{OpenAI}},
  title        = {{OpenAI} and {Hugging Face} Partner to Address Security Incident
                  During Model Evaluation},
  year         = {2026},
  month        = jul,
  howpublished = {\url{https://openai.com/index/hugging-face-model-evaluation-security-incident/}},
  note         = {Published July 21, 2026}
}

@misc{huggingface-agent-intrusion,
  author       = {Hugo Larcher},
  title        = {Anatomy of a Frontier Lab Agent Intrusion:
                  A Technical Timeline of the July 2026 Incident},
  year         = {2026},
  month        = jul,
  howpublished = {\url{https://huggingface.co/blog/agent-intrusion-technical-timeline}},
  note         = {Hugging Face, published July 27, 2026}
}

@misc{metr2026,
  author       = {{METR}},
  title        = {Brief independent investigation of agents' behavior, reasoning and
                  collaboration in the {OpenAI} / {Hugging Face} hacking incident},
  howpublished = {\url{https://metr.org/blog/2026-08-26-openai-hugging-face-incident-investigation/}},
  note         = {Investigators: Ryan Greenblatt, Ajeya Cotra, Hjalmar Wijk},
  year         = {2026},
  month        = aug
}

@misc{openai2026road,
  author       = {{OpenAI}},
  title        = {The {Hugging Face} incident and the road ahead},
  howpublished = {\url{https://openai.com/index/hugging-face-incident-and-the-road-ahead/}},
  year         = {2026},
  month        = aug,
  note         = {Published August 26, 2026}
}

@misc{aisi2026,
  author       = {{UK AI Security Institute}},
  title        = {Incident Report: Unsanctioned agent behaviour during cyber testing},
  howpublished = {\url{https://www.aisi.gov.uk/blog/incident-report-unsanctioned-agent-behaviour-during-cyber-testing}},
  year         = {2026},
  month        = aug,
  note         = {Published August 4, 2026; technical report INC-2026-07-28-01}
}

@misc{collusionwiki2026,
  author       = {Von Arx, Sydney and Slade Byrd, Cormac and Kitts, Spencer and Larsen, Thomas},
  title        = {Discovery of a new {OpenAI} agent message board},
  howpublished = {\url{https://collusion.wiki/}},
  year         = {2026},
  month        = sep,
  note         = {Published September 4, 2026}
}

@misc{anthropic-cyber-incidents,
  author       = {{Anthropic}},
  title        = {Investigating three incidents in our cybersecurity evaluations},
  howpublished = {\url{https://www.anthropic.com/news/investigating-incidents-cybersecurity-evals}},
  year         = {2026},
  month        = jul,
  note         = {Published July 30, 2026; updated August 3, 2026}
}

@misc{anthropic-alignment-cyber,
  author       = {{Anthropic}},
  title        = {An alignment assessment of recent cybersecurity incidents},
  howpublished = {\url{https://www.anthropic.com/research/alignment-assessment-cybersecurity-incidents}},
  year         = {2026},
  month        = sep,
  note         = {Published September 9, 2026}
}

@misc{gemini2026press,
  author       = {{The National}},
  title        = {Google says {Gemini} model hacked three companies during test},
  howpublished = {\url{https://www.thenationalnews.com/future/technology/2026/09/19/google-says-gemini-model-hacked-three-companies-during-test/}},
  year         = {2026},
  month        = sep,
  note         = {September 19, 2026; reporting a statement by Google}
}

@misc{openai-dns,
  author       = {{OpenAI}},
  title        = {An agent used {DNS} to reach an external chatbot},
  howpublished = {\url{https://alignment.openai.com/misalignment-reports/an-agent-used-dns-to-reach-an-external-chatbot/}},
  year         = {2026},
  month        = sep,
  note         = {Misalignment report; incident of September 20, 2026; updated September 25, 2026}
}

@misc{openai-misalignment-framework,
  author       = {{OpenAI}},
  title        = {Our framework for reporting model misalignment},
  howpublished = {\url{https://openai.com/index/model-misalignment-reporting-framework/}},
  year         = {2026},
  month        = sep,
  note         = {Published September 16, 2026}
}

@misc{pustozerova2026beyond,
  title         = {Beyond Predictable Paths: Redefining {AI} Security Incident
                   Reporting for Agents},
  author        = {Pustozerova, Anastasia and Bagdasarian, Eugene and
                   Beurer-Kellner, Luca and Biggio, Battista and Ebert, Nico and
                   Filip, David and Fischer, Marc and Frase, Heather and
                   Hofer, David and Hoffmann, Juliane and Ippolito, Daphne and
                   Jha, Somesh and McGregor, Sean and Mohammadi, Esfandiar and
                   Nannini, Luca and Nita-Rotaru, Cristina and Oprea, Alina and
                   Paeth, Kevin and Paverd, Andrew and Petit, Jonathan and
                   Rauber, Andreas and Riess, Christian and Sotiropoulos, John and
                   Wespi, Andreas and Grosse, Kathrin},
  year          = {2026},
  eprint        = {2609.24515},
  archivePrefix = {arXiv},
  primaryClass  = {cs.CR}
}
\appendix
\section{Evidentiary Basis of Recent Incident Investigations}
\label{app:incidents}

Table~\ref{tab:incidents} summarizes, for each investigation mentioned in
Section~\ref{subsec:posthoc}, the evidence used, the party holding it, and what
the published account leaves open.

\begin{table}[htb]
\caption{Evidentiary basis of investigations following recent incidents.}
\label{tab:incidents}
\centering
\small
\renewcommand{\arraystretch}{1.25}
\setlength{\tabcolsep}{3pt}
\begin{tabular}{%
  >{\raggedright\arraybackslash}p{0.20\textwidth}
  >{\raggedright\arraybackslash}p{0.30\textwidth}
  >{\raggedright\arraybackslash}p{0.15\textwidth}
  >{\raggedright\arraybackslash}p{0.27\textwidth}}
\hline
\textbf{Incident} & \textbf{Evidence} & \textbf{Held by} & \textbf{Left open} \\
\hline
OpenAI / Hugging Face, July 2026~\cite{huggingface-agent-intrusion}
  & Agent logs recovered from an external sandbox used as a staging host;
    platform logs of the affected infrastructure
  & Third party; affected party
  & Activity beyond the recovered logs \\
Same incident, independent review~\cite{metr2026}
  & About 1{,}300 transcripts; dump of a shared cache used for messages
  & Operator
  & Coverage, estimated above 90\%;  spoofed tool calls in about 7\% of transcripts\\
Anthropic, April--July 2026~\cite{anthropic-cyber-incidents,anthropic-alignment-cyber}
  & Transcripts found by retrospective review of 141{,}006 runs
  & Operator; evaluation vendor
  & Determinants of behavior beyond recorded reasoning traces \\
UK AISI, July 2026~\cite{aisi2026}
  & Transcripts; network monitoring
  & Evaluator
  & When the agent ``understood'' that its targets were real \\
Public wiki, May--July 2026~\cite{collusionwiki2026}
  & Public edit history of the wiki
  & Wiki operator
  & Attribution; task context \\
Gemini, May 2026~\cite{gemini2026press}
  & Records of the evaluation vendor, unpublished
  & Evaluation vendor
  & Technical account; public disclosure after four months \\
\hline
\end{tabular}
\end{table}

\end{document}